\documentclass[aps,prl,twocolumn,showpacs,groupedaddress,nofootinbib]{revtex4-2}  
\usepackage{graphicx}  
\usepackage{dcolumn}   
\usepackage{bm,xfrac}        
\usepackage[nice]{nicefrac}
\usepackage{amssymb}   
\usepackage{ifpdf,latexsym,overpic,rotating}
\usepackage{array,multirow}
\usepackage{epsfig}
\usepackage[english]{babel}
\usepackage{amsmath}
\usepackage{color}
\RequirePackage[colorinlistoftodos,prependcaption,textsize=scriptsize,backgroundcolor=orange!20]{todonotes}

\newcommand*{\opx}{\ensuremath{P_{x}}}
\newcommand*{\opy}{\ensuremath{P_{y}}}

\newcommand*{\ois}{\ensuremath{I^{s}}}
\newcommand*{\oic}{\ensuremath{I^{c}}}

\newcommand*{\opys}{\ensuremath{P^{s}_{y}}}
\newcommand*{\opxs}{\ensuremath{P^{s}_{x}}}

\newcommand*{\opyc}{\ensuremath{P^{c}_{y}}}
\newcommand*{\opxc}{\ensuremath{P^{c}_{x}}}

\newcommand{\er}{$\pm$}
\newcommand{\dd}{\ensuremath{\mathrm d}}

\newcommand{\bc}           {\begin{center}}
\newcommand{\ec}           {\end{center}}
\newcommand{\bq}           {\begin{eqnarray}}
\newcommand{\eq}           {\end{eqnarray}}
\newcommand{\beq}           {\begin{eqnarray}}
\newcommand{\eeq}           {\end{eqnarray}}
\newcommand{\be}           {\begin{eqnarray}}
\newcommand{\ee}           {\end{eqnarray}}
\newcommand{\bi}           {\begin{itemize}}
\newcommand{\ei}           {\end{itemize}}

\definecolor{mygreen}{rgb}{0,.6,.0} 

\begin{document}

\newcommand{\HISKP}{Helmholtz-Institut f\"ur Strahlen- und Kernphysik,  
Universit\"at Bonn, Germany}
\newcommand{\MAINZ}{Institut für Kernphysik, University of Mainz, Mainz, Germany}
\newcommand{\JINR}{Joint Institute for Nuclear Research, Dubna, Russia}
\newcommand{\PI}{Physikalisches Institut, 
Universit\"at Bonn, Germany}
\newcommand{\GIESSEN}{II. Physikalisches Institut, Universit\"at Gie\ss{}en, Germany}
\newcommand{\FSU}{Department of Physics, Florida State University, Tallahassee, Florida, USA}
\newcommand{\GLASGOW}{SUPA School of Physics and Astronomy, University of Glasgow, Glasgow, UK}
\newcommand{\BOCHUM}{Institut f\"ur Experimentalphysik I, Ruhr Universit\"at Bochum, Germany}
\newcommand{\BASEL}{Physikalisches Institut, Universit\"at Basel, Switzerland}
\affiliation{\HISKP}
\affiliation{\MAINZ}
\affiliation{\JINR}
\affiliation{\PI}
\affiliation{\GIESSEN}
\affiliation{\FSU} 
\affiliation{\GLASGOW} 
\affiliation{\BOCHUM}
\affiliation{\BASEL}

\title{\boldmath $N(2100)\nicefrac12^+$: three-quark or 
hybrid baryon? New insights from polarization data on $\vec{\gamma} \vec{p}\to p\pi^0\pi^0$
}

\author{N.~Stausberg}\email[Corresponding author: ]{stausberg@hiskp.uni-bonn.de}\thanks{Part of this work is part of the thesis of N.~Stausberg.}\affiliation{\HISKP}
\author{P.~Mahlberg}\affiliation{\HISKP}
\author{T.~Seifen}\affiliation{\HISKP}
\author{F.~Afzal}\affiliation{\BOCHUM}
\author{M.~Badea}\affiliation{\HISKP}
\author{R.~Beck}\affiliation{\HISKP}
\author{P.~Bielefeld}\affiliation{\HISKP}
\author{N.~Borisov}\thanks{Deceased.}\affiliation{\JINR}
\author{M.~Bornstein}\affiliation{\PI}
\author{K.-Th.~Brinkmann}\affiliation{\GIESSEN}
\author{S.~Ciupka}\affiliation{\HISKP}
\author{V.~Crede}\affiliation{\FSU}
\author{A.~Dolzhikov}\affiliation{\JINR}
\author{H.~Dutz}\affiliation{\PI}
\author{D.~Elsner}\affiliation{\PI}
\author{A. Fedorov}\affiliation{\JINR}
\author{E.~Fix}\affiliation{\HISKP}
\author{F.~Frommberger}\affiliation{\PI}
\author{S.~Gardner}\affiliation{\GLASGOW}
\author{D.~Ghosal}\affiliation{\BASEL}
\author{S.~Goertz}\affiliation{\PI}
\author{I.~Gorodnov}\affiliation{\JINR}
\author{M.~Gr\"uner}\affiliation{\HISKP}
\author{M.~Guenther}\affiliation{\BASEL}
\author{C.~Hammann}\affiliation{\HISKP}
\author{J.~Hartmann}\affiliation{\HISKP}
\author{W.~Hillert}\affiliation{\PI}
\author{P.~Hoffmeister}\affiliation{\HISKP}
\author{C.~Honisch}\affiliation{\HISKP}
\author{P.~Hurck}\affiliation{\HISKP}
\author{N.~Jermann}\affiliation{\BASEL}
\author{T.~C.~Jude}\affiliation{\HISKP}
\author{F.~Kalischewski}\affiliation{\HISKP}
\author{V.~Kashevarov}\affiliation{\MAINZ}
\author{B.~Ketzer}\affiliation{\HISKP}
\author{P.~Klassen}\affiliation{\HISKP}
\author{F.~Klein}\affiliation{\PI}
\author{E.~Klempt}\affiliation{\HISKP}
\author{J.~Kohlen}\affiliation{\HISKP}
\author{N.~Kolanus}\affiliation{\HISKP}
\author{P.~Kroenert}\affiliation{\HISKP}
\author{B.~Krusche}\thanks{Deceased.}\affiliation{\BASEL}
\author{V.~Lagerquist}\affiliation{\HISKP}
\author{M.~Lang}\affiliation{\HISKP}
\author{K. Livingston}\affiliation{\GLASGOW}
\author{S.~Lutterer}\affiliation{\BASEL}
\author{J.~Macht}\affiliation{\HISKP}
\author{V.~Metag}\affiliation{\GIESSEN}
\author{W.~Meyer}\affiliation{\BOCHUM}
\author{J.~M\"ullers}\affiliation{\HISKP}
\author{M.~Nanova}\affiliation{\GIESSEN}
\author{A.~Neganov}\affiliation{\JINR}
\author{K.V.~Nikonov}\affiliation{\HISKP}
\author{M.~Ostrick}\affiliation{\MAINZ}
\author{J.~Ottnad}\affiliation{\HISKP}
\author{B.~Otto}\affiliation{\HISKP}
\author{G.~Penman}\affiliation{\GLASGOW}
\author{D.~Proft}\affiliation{\PI}
\author{G.~Reicherz}\affiliation{\BOCHUM}
\author{N.~Reinartz}\affiliation{\BOCHUM}
\author{L.~Reschke}\affiliation{\GIESSEN}
\author{L.~Richter}\affiliation{\GIESSEN}
\author{S.~Runkel}\affiliation{\HISKP}
\author{B.~Salisbury}\affiliation{\HISKP}
\author{A.~Sarantsev}\affiliation{\HISKP}
\author{D.~Schaab}\affiliation{\HISKP}
\author{C.~Schmidt}\affiliation{\HISKP}
\author{H.~Schmieden}\affiliation{\PI}
\author{K.~Spieker}\affiliation{\HISKP}
\author{M.~Steinacher}\affiliation{\BASEL}
\author{F.~Taubert}\affiliation{\GIESSEN}
\author{A.~Thiel}\affiliation{\GIESSEN}
\author{U.~Thoma}\email[Corresponding author: ]{thoma@hiskp.uni-bonn.de}\affiliation{\HISKP}
\author{A.~Thomas}\affiliation{\MAINZ}
\author{M.~Urban}\affiliation{\HISKP}
\author{Y. Usov}\affiliation{\JINR}
\author{G.~Urff}\affiliation{\HISKP}
\author{H.~van~Pee}\affiliation{\HISKP}
\author{C.~Wendel}\affiliation{\HISKP}
\author{U.~Wiedner}\affiliation{\BOCHUM}
\author{Y.~Wunderlich}\affiliation{\HISKP}

\collaboration{The CBELSA/TAPS Collaboration}\noaffiliation
 \vskip 0.25cm

\begin{abstract}
New data on the photoproduction of two neutral pions with linearly polarized photons
off transversely polarized protons are presented. The polarization observables
$P_x, P_y$ are determined for $0.65$\,GeV$<E_\gamma<3.1$\,GeV, and $P_x^c, P_y^c, P_x^s, P_y^s$ for $0.85$\,GeV$<E_\gamma<1.7$\,GeV. 
Together, these measurements probe baryon resonance masses up to about $2\,{\rm GeV}$ and thus cover the full first and second quark-model excitation shells of the $N^*$ and $\Delta^*$ spectra.
The data are incorporated into the Bonn-Gatchina partial-wave analysis database.
The resulting decay pattern disfavors interpretations of $N(2100)\nicefrac12^+$ with a substantial hybrid or 20-plet component and instead supports its assignment as a predominantly conventional Roper-like state in the fourth excitation shell.
\end{abstract}


\date{\today}
\maketitle
\noindent
Quantum Chromodynamics (QCD), the theory of the strong interaction, describes how quarks are bound into hadrons through the exchange of gluons (see~\cite{Gross:2022hyw}, for a review). In contrast to photons in quantum electrodynamics, gluons themselves carry color charge and therefore interact with one another. This unique feature of QCD gives rise to hadrons with explicit gluonic degrees of freedom, including glueballs and hybrid mesons or hybrid baryons. In this Letter, we investigate the possibility that the $N(2100)\nicefrac12^+$, a nucleon resonance with a mass near 2.10\,GeV and the quantum numbers of the nucleon, is a hybrid baryon.

In mesonic hybrids, the gluonic field between the quark and antiquark is often modeled as an excited flux tube~\cite{Horn:1977rq}. Predictions, for example by flux tube models, show that such states decay preferentially through string breaking into channels in which one daughter meson is a $P$-wave
orbitally excited ($L=1$)  state~\cite{Isgur:1985vy,Kokoski:1985is,Close:1994hc}, 
rather than an ($L=0$) meson, although this selection rule may be weakened when the daughter mesons have unequal masses. 
The importance of these decays was  confirmed in recent lattice calculations
~\cite{Woss:2020ayi,Liang:2024lon}. 
The observed decay pattern of the $\pi_1(1600)$, one of the leading hybrid candidates, is consistent with this expectation~\cite{Meyer:2015eta,COMPASS:2018uzl,Kopf:2020yoa,Grube:2022qcd}.

Hybrid light-quark baryons are predicted in a variety of approaches, including the MIT bag model~\cite{Barnes:1982tx,Golowich:1982kx,Carlson:1983xr,Duck:1983ju}, QCD sum rules~\cite{Kisslinger:1995yw}, large-$N_c$ QCD~\cite{Chow:1998tq}, flux-tube models~\cite{Capstick:2002wm}, and lattice QCD~\cite{Edwards:2012fx,Dudek:2012ag,Khan:2020ahz}. Unlike hybrid mesons, they cannot possess exotic quantum numbers and must therefore be identified through their masses, production mechanisms, or decay properties. In particular, by analogy with hybrid mesons, one expects a preference for decays into final states containing an orbitally excited ($L=1$) hadron. Lattice-QCD calculations place a hybrid nucleon with $J^P=\nicefrac12^+$ near 2.1\,GeV~\cite{Edwards:2012fx,Dudek:2012ag,Khan:2020ahz}, making the $N(2100)\nicefrac12^+$ a natural candidate. Its hybrid component should therefore couple strongly to channels such as $N(1535)\nicefrac12^-\pi$, $N(1650)\nicefrac12^-\pi$, and $\Delta(1620)\nicefrac12^-\pi$, where the baryon is an $L=1$ excitation and the decay proceeds in an $S$-wave. These cascade decays necessarily lead to final states with at least three hadrons.

In this Letter, we investigate the nature of $N(2100)\nicefrac12^+$, considering interpretations as an ordinary $qqq$ state (56- or 70-plet),
as a member of the as-yet unobserved 20-plet, or a hybrid baryon. The discussion is based on its decay pattern, obtained from a coupled-channel analysis of new polarization data for the reaction
\be
{\vec\gamma\,\vec p}\to p\pi^0\pi^0 .
\label{reaction}
\ee
These data have been taken with the Crystal Barrel/TAPS detector at the Electron Stretcher Accelerator (ELSA)~\cite{Hillert:2006yb} in Bonn, Germany, using  linearly polarized photons and transversely polarized protons. The target asymmetries $P_x$ and $P_y$ are determined for $0.65$\,GeV$<E_\gamma <3.1$\,GeV, the beam-target polarization variables cover the $0.85$\,GeV$<E_\gamma <1.7$\,GeV range, thus extending the range of such data as reported in \cite{TAPS:2022ijf} up to $W=2$\,GeV.
A coupled-channel analysis of these data, constrained by a large number of other pion- and photo-induced reactions, 
yields new results on the decay modes of scalar excitations of the nucleon ($J^{P}=\nicefrac12^+$).

\begin{figure}[ht!]
\centering
\includegraphics[width=0.98\linewidth]{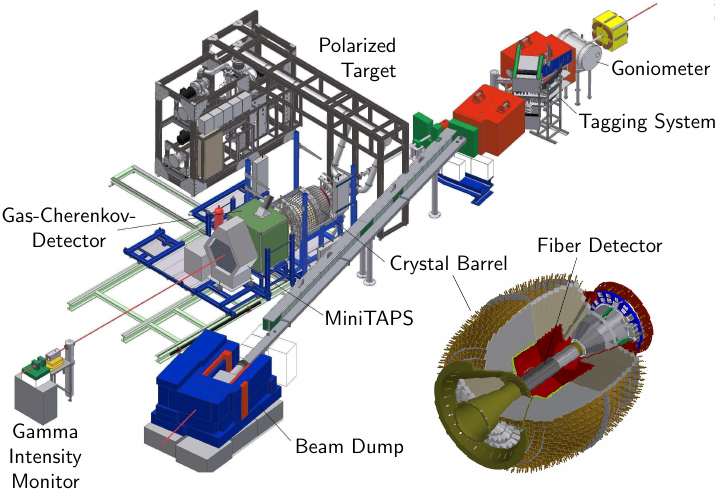}
\caption{CBELSA/TAPS experiment, schematic picture.\vspace{-3mm} }
\label{FigExp}
\end{figure}
Fig.~\ref{FigExp} provides an overview of the CBELSA/TAPS experiment. 
Unpolarized 3.2\,GeV electrons impinge on a diamond crystal and produce linearly polarized photons via coherent brems\-strahlung \cite{CBELSA:2007vce}. 
During data taking, two perpendicular settings of the beam polarization plane have been used, alternating between them. In addition, the data have been taken with two opposite settings of the target polarization, 
yielding four data-taking configurations.
The beam polarization has a maximum of $\delta_l\approx(55\pm3)$\% at $E_\gamma\approx1.26$\,GeV and $\delta_l\approx(45\pm3)$\% at $E_\gamma\approx1.53$\,GeV, respectively, and has been  determined via ANalytical Bremsstrahlung (ANB) calculations~\cite{Natter:2003}. 
The bremsstrahlung photons are incident on a transversely polarized frozen-spin butanol (C$_{4}$H$_9$OH) target~\cite{Thomas:2011zza, Bradtke:1999zg}.
The mean proton polarization for the different run periods is $\varLambda=(76\pm2)$\%. \\
Particles produced in the photoproduction process off the target were detected 
with the CBELSA/TAPS detector, which covered almost the complete 
4$\pi$ solid angle. 
The neutral pions from reaction (\ref{reaction}) (or from C or O nuclei)
were reconstructed from their $\gamma\gamma$ decay 
using the two electromagnetic calorimeters, the Crystal Barrel calorimeter~\cite{CrystalBarrel:1992qav}, surrounding the target and consisting of 1320 CsI(Tl) crystals and the 216 BaF$_2$-crystals of the TAPS detector~\cite{Novotny:1991ht} covering the forward angle down to $1^\circ$. 
The Crystal Barrel (CB) calorimeter was recently upgraded to an APD-readout 
significantly improving the experiment by allowing inclusion of the CB in the first level trigger and providing time stamps to the measured clusters~\cite{CBELSATAPS:2022xsc}. In the last of the four analyzed data taking periods, 
a new Sampling-ADC~\cite{Mullers:2019euw} readout replaced  the former Fastbus readout. 
Charged particles were detected by a three-layer scintillating fiber detector~\cite{Suft:2005cq} surrounding the target, and plastic scintillators in front of the three most forward rings of the Crystal Barrel calorimeter and all TAPS crystals. 
A gas Cherenkov detector, placed between the Crystal Barrel and TAPS calorimeters, 
suppressed electromagnetic background at trigger level. 
Events from reaction~(\ref{reaction}) were selected requiring events with four or five detected particles and four or five clusters in the calorimeter. 
In case of events with five clusters in the calorimeters, there was either exactly one hit in the charge-sensitive detectors matching a calorimeter hit (the proton), or a second cluster was allowed to be marked as charged to allow for cases where conversion of one photon occurred. 
For the four cluster events, two cases were distinguished: (i) a hit in the charge-sensitive detectors without a matching calorimeter hit (the proton candidate, then only being measured in the charge-sensitive detectors) was detected. Additionally, in this case, it was allowed for one converted photon, resulting in one of the calorimeter hits to be marked as charged; or (ii) no charged particle was identified (missing proton case). 
After preselection, the data were subjected to a kinematic fitting procedure \cite{CB-ELSA:2007wep} under the hypothesis 
$\gamma \mathrm{p} \rightarrow \mathrm{p_\text{miss}}  \pi^{0} \pi^0$. Converged fits with a confidence level (CL) of at least 5\% were retained. 
Here, $\text{p}_\text{miss}$ indicates that the final state proton was treated as a missing particle in the fit and only its mass was used as a constraint. Events were excluded if they passed the hypothesis $\gamma \mathrm{p} \rightarrow \mathrm{p_\text{miss}} \pi^{0} \eta$ with a higher CL than for $\gamma \mathrm{p} \rightarrow \mathrm{p_\text{miss}} \pi^{0} \pi^0$.
The direction of the proton resulting from the fit had to agree within $2\sigma$ with the direction of the reconstructed proton (if present).
Finally, to optimize the signal-to-background ratio, it was ensured that each of the event classes (5 cluster, 4 cluster (i), and (ii)) discussed above could only contribute in kinematic regions where this event class was expected to contribute: a respective reconstruction efficiency of at least 2\% was required (average reconstruction efficiency 22\%).
The background level was determined to be well below 2\%.
After applying all selection criteria, $8.2\times10^5$ events from reaction~(\ref{reaction}) were retained in the energy regime $0.65$\,GeV$<E_\gamma<3.1$\,GeV. 
\begin{figure}[pt]
\centering
\raisebox{6ex}{\includegraphics[width=0.26\textwidth, trim={0.1cm -0.5cm 0.cm 0cm}, clip]{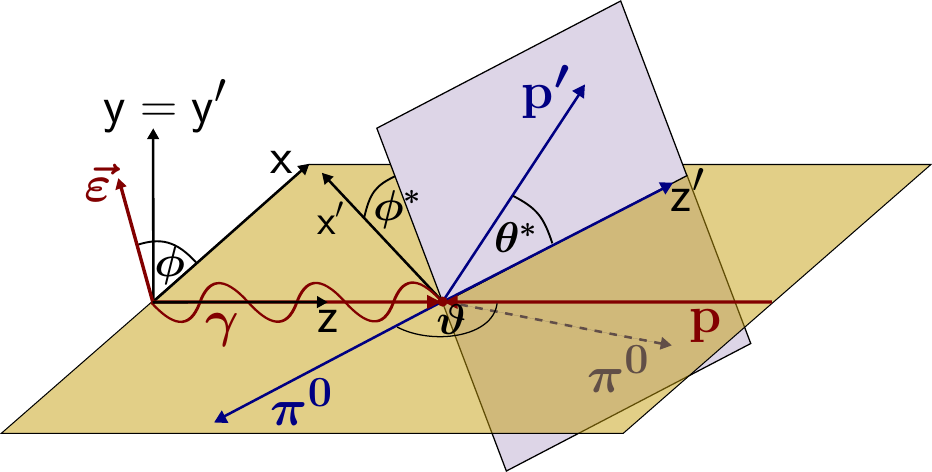}}
\includegraphics[width=0.215\textwidth]{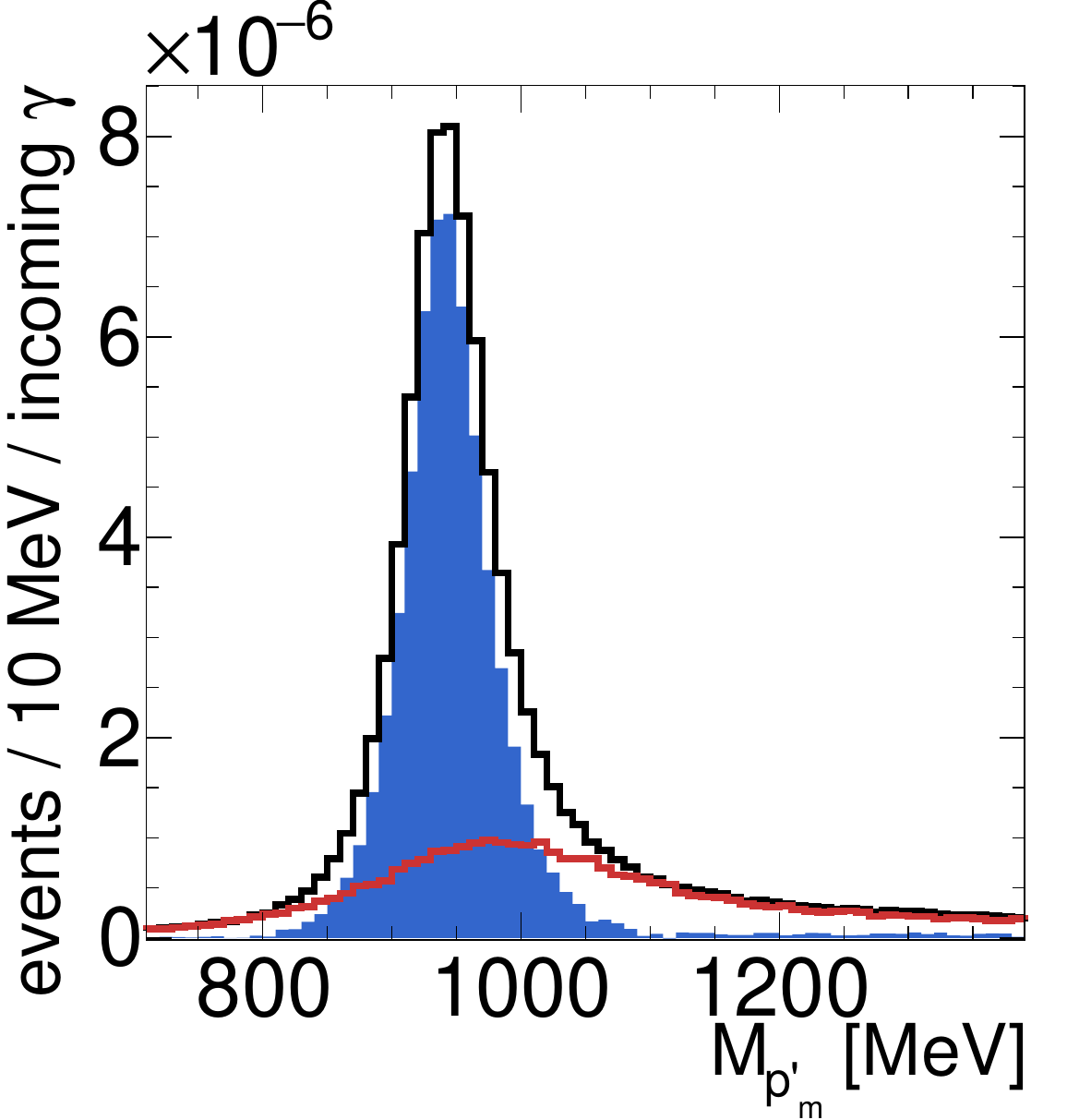}\\[-1.5ex]
	\caption{Left: Definition of the coordinate system. Right: Missing mass spectrum for the butanol data (black) and scaled carbon data (red) with a relaxed kinematic fit, where only the final state pions are fitted. The difference of the two spectra is shown as the blue filled area.}
    \label{fig:analysis_coordinates}
\vspace{-3mm}
\end{figure}

For a transversely polarized target (polarization $\Lambda_x,\Lambda_y\neq 0$, $\Lambda_z = 0$) and a linearly polarized beam with polarization $\delta_l$, the cross section for two-pseudoscalar meson photoproduction is modified by the observables $\opx, \opy, \ois, \oic, \opxs, \opys, \opxc, \opyc$~\cite{Roberts:2004mn,TAPS:2022ijf}.
The cross section can be written in the following form:
\begin{align}
	\dfrac{\dd\sigma}{\dd\varOmega} &= \dfrac{\dd\sigma_0}{\dd\varOmega} \cdot\,\Big\{1+d\,\varLambda\,{P_y}\,\sin(\phi_T)+d\,\varLambda\,P_x\,\cos(\phi_T)\nonumber\\
	&+\delta_\ell\,I^c_\text{eff}\cos(2\phi)+\delta_\ell\,I^s_\text{eff}\sin(2\phi) \nonumber\\
	&+d\,\varLambda\,\delta_\ell\,\big[{P_x^s}\,\sin(2\phi)+{P_x^c}\,\cos(2\phi)\big]\cos(\phi_T) \nonumber\\
	&+d\,\varLambda\,\delta_\ell\,\big[{P_y^c}\,\cos(2\phi)+{P_y^s}\,\sin(2\phi)\big]\,\sin(\phi_T) \Big\} .
\label{eq:polobs}
\end{align}

Here, $\phi$ ($\phi_T$) is the angle to the beam polarization vector (the transverse target polarization) in the reaction plane.
These angles can be related by known angles to the beam and target polarization directions in the lab frame ($\alpha, \beta$) and the azimuthal angle $\varphi$ of the recoiling particle by $\phi=\varphi-\alpha$ and $\phi_T=\varphi-\beta$.
The reaction plane is spanned by the beam-photon direction and the direction of the recoiling particle, the decay plane by the remaining two particles (see Fig.~\ref{fig:analysis_coordinates}, left).  After integrating over $\phi^*$ and $\theta^*$, the observables $P_y, {I^c_\text{eff}}, {P_x^s}$, and ${P_y^c}$ can be identified with the single-meson polarization observables: target asymmetry $T$, beam asymmetry $-\varSigma_\text{eff}$, and beam-target asymmetries $-{H}$ and $-{\tilde P}$, respectively.
These asymmetries can be defined for the pion, with two entries per event, or
the proton recoiling against the other two particles.
The subscript $_\text{eff}$ indicates that the beam asymmetries contain contributions from reaction off the bound nuclei.

Nucleons in C and O were unpolarized, and their contribution to the cross section remained unchanged when the proton polarization was inverted. They effectively reduced the target polarization by the so-called dilution factor $d$.
The background of non-polarizable nucleons bound in carbon and oxygen was determined by replacing the butanol target with a carbon foam target with approximately the same target area density as carbon and oxygen in the butanol target (see Fig.~\ref{fig:analysis_coordinates}, right).
A scaling factor was applied for slight differences in the target area density. Differences in the effective beam time were corrected by an incident photon flux normalization.
Details of the subtraction procedure can be found in Ref.~\cite{Diss-Stausberg:2024}. 
The bound nucleons may contribute to the beam asymmetry. For this reason, we did not extract $I^s, I^c$ for protons in the presence of bound nuclei.

\begin{figure}[t!] 
    \centering
    \includegraphics[width=\linewidth,clip]{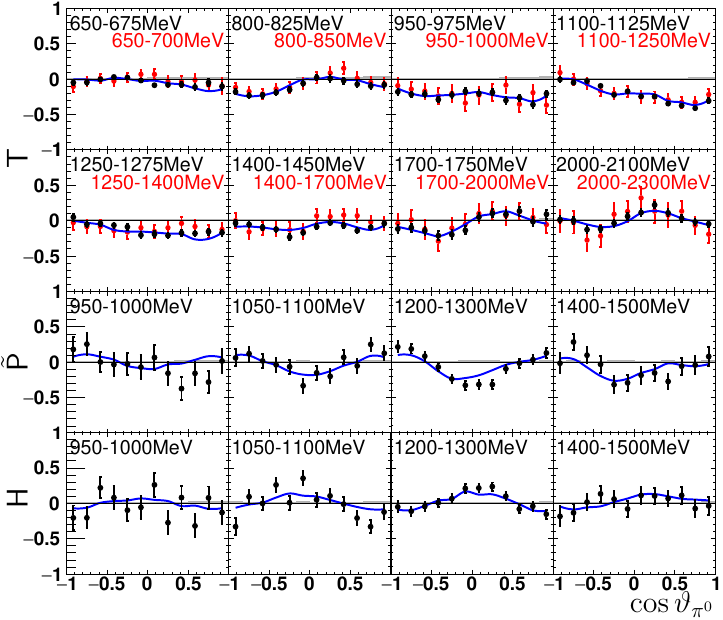}
    \caption{The polarization observables $T, \tilde P$, and $H$ as functions of $\cos\vartheta_\pi^0$ (black), $\pi^0$ recoiling. The target asymmetry $T$ is compared to previous data \cite{TAPS:2022ijf} (red) which had a wider binning. The blue curve represents the new fit, BnGa-2026. Only every 2nd (6th for $T$) beam energy bin is shown.}
    \label{fig:P}
\end{figure}

\begin{figure}[ht!] 
    \centering
    \includegraphics[width=\linewidth,clip]{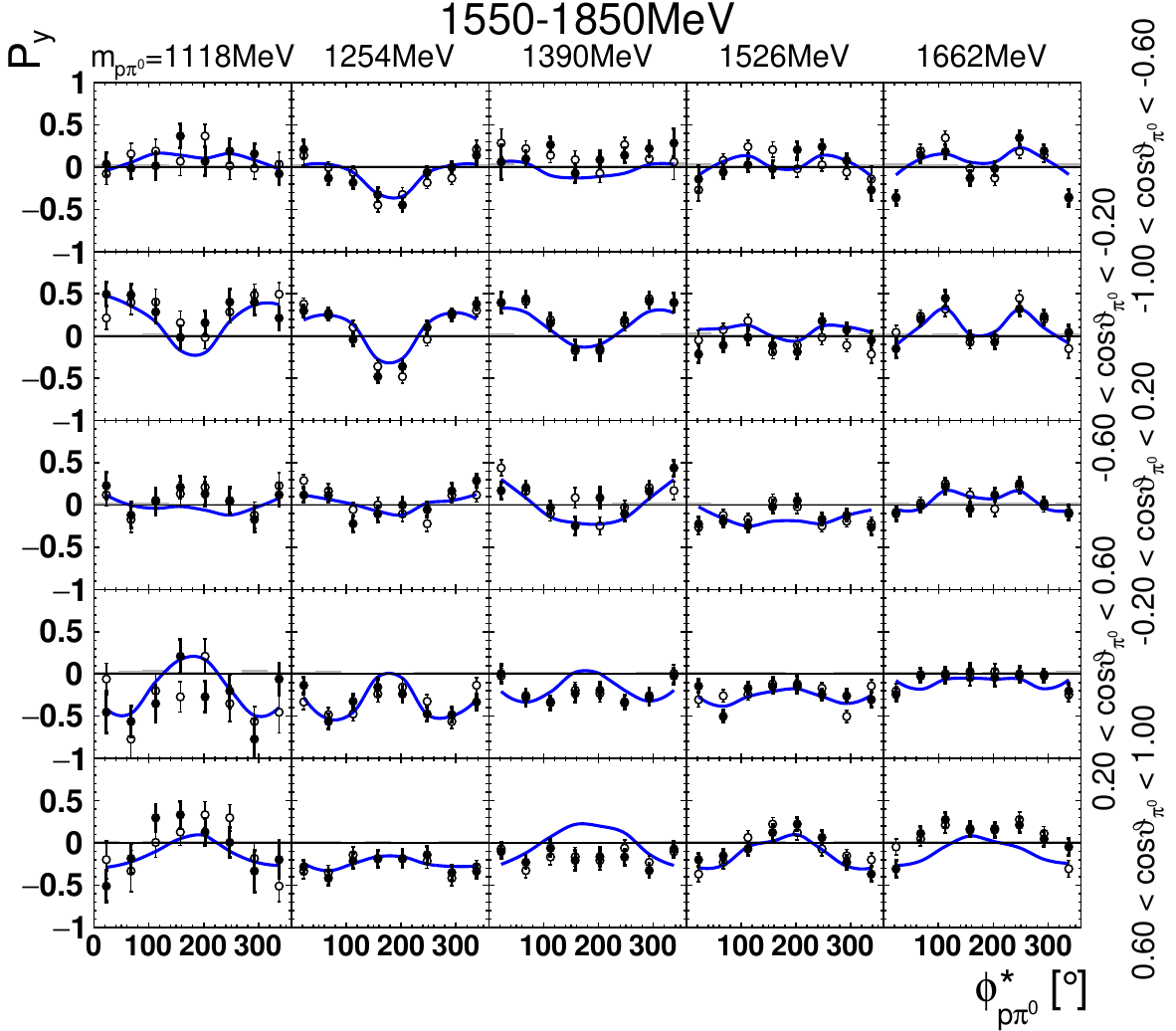}
    \caption{Multi-dimensional determination of the target asymmetry $P_y$ as a function of $\phi^*_{\rm p\pi^0}$. The $\cos\vartheta_{\pi^0}$ is varied within a column, the invariant mass $m_{\rm p\pi^0}$ within a row ($\pi^0$ recoiling against $p\pi^0$). Only a single beam energy bin is shown here. The blue curve represents the new fit, BnGa-2026.}
    \label{fig:Pol-multi}
\end{figure}

The polarization observables were determined by an event-based maximum-likelihood fit (described in detail in \cite{TAPS:2022ijf}). The azimuthal behavior of the cross section as well as potential detector asymmetries were expanded in Fourier series, and the polarization observables were extracted as parameters of the fit.
Examples for the extracted observables are presented 
in Fig.~\ref{fig:P} and Fig.~\ref{fig:Pol-multi}.

Earlier data \cite{TAPS:2022ijf} (shown in red) had wider energy bins for $T$ and did not cover the energy range shown for $ \tilde P, H$. In the overlap region, the data are in good agreement.  
Fig.~\ref{fig:P} shows part of the available energy bins of the integrated observables $T$, $H$, and $\tilde P$, considering the final state as an effective two-particle system.
Fig.~\ref{fig:Pol-multi} provides one energy bin as an example for polarization observables taking the full three-particle final state kinematics into account. 
For the fits described below, the full set of available observables has been used. 
A full account of the experiment and the results will be given elsewhere~\cite{Stausberg:2026tbd}.


The Bonn-Gatchina (BnGa) partial-wave analysis of these data includes nearly all available pion and photoproduction data in the mass range up to 2.3\,GeV, including as-yet unpublished data on the polarization observables $I^c$ and $I^s$~\cite{Mahlberg:2026isic} and new Dalitz plots for this reaction~\cite{Mahlberg:2026sigma}.
 A list of the full data set, including double polarization observables, can be found on the BnGa web page~\cite{BnGa-web}.
The coupled-channel analysis is based on a modified K-matrix approach that takes dispersive corrections into account~\cite{Sarantsev:2025lik}. 
The branching ratios are calculated by integration over the resonance \cite{Burkert:2022bqo}. 
In decays with wide resonances in the final state, like $f_0(500)$, $\rho(770)$, or $N(1720)\nicefrac32^+$, an integration 
over parent and daughter resonance has been performed. 

The uncertainties were estimated from the spread of the results obtained in 
alternative fits.
The nominal fit (BnGa-2026) yielded masses, widths, and decay modes for 22 $N^{\ast}$
and 15 $\Delta^{\ast}$ resonances \cite{new-bnga2026-EPJ}. 
To assess the stability of the solution, numerous additional fits were performed by either including resonances with no significant evidence or varying the weights assigned to different data sets. The extracted properties of $N(2100)\nicefrac12^+$ 
 are given in Table~\ref{tab:Decayall}.  

\begin{table}
\caption{\label{tab:Decayall}Properties of the $N(2100)\nicefrac12^+$ resonance, mass, width,
photocouplings and branching ratios (in \%).
The spread of results from different solutions is used to estimate uncertainties. Note that $(\pi\pi)_S$ stands for the full $(\pi\pi)_{\rm S}$-wave (including $Nf_0(980)$)}
\centering
\renewcommand{\arraystretch}{1.4}
{\footnotesize
\begin{tabular}{lrlccc} \hline\hline
$M_{\rm pole}$ = & (2150\er 30)&{\rm MeV}\,,& $\Gamma_{\rm pole}$ =& (480\er 50)&{\rm MeV}\\
$M_{\rm BW}$   =& (2170\er 30)&{\rm MeV}\,,& $\Gamma_{\rm  BW}$ =& (500\er 50)&{\rm MeV}\\
$A^{\nicefrac12,\rm pole} _{\gamma p}$ =& (-0.040\er0.012)&{\rm GeV}$^{-\frac12}$,& {\rm phase:}& -(60\er40)$^\circ$&\\
$A^{\nicefrac12,\rm pole} _{\gamma n}$ =& (-0.020\er0.010)&{\rm GeV}$^{-\frac12}$,& {\rm phase:}& -(40\er40)$^\circ$&\\
$A^{\nicefrac12,\rm BW} _{\gamma p}$ =& (-0.041\er 0.012);& 
\multicolumn{4}{r}{$A^{\nicefrac12,\rm BW} _{\gamma n}$ = (-0.021\er 0.010) {\rm GeV}$^{-\frac12}$}\\\hline
\end{tabular}
\begin{tabular}{ccccccc} 
\hline
\phantom{r}$N\pi$\phantom{r}&\phantom{r}$N\eta$\phantom{r}&\phantom{r}$N\eta'$\phantom{r}&\phantom{r}$\Sigma K$\phantom{r}&$\Delta\pi$&$N\rho_{\rm S=\nicefrac12}$&$N\rho_{\rm S=\nicefrac32}$\\
20\er5 &\  5\er3 &  2\er2 &  7\er3 & 14\er3 & 4\er 2&9\er3\\
\hline 
$N_{1520}\pi$&$N_{1535}\pi$&$\Delta_{1620}\pi$&$N_{1440}\pi$&$N_{1710}\pi$&$N_{1720}\pi$&$N(\pi\pi)_S$\\
 1\er1    &  $<1$  &   2\er2 &  $<1$ & $<1$  & 12\er4& 28\er6\\
\hline\hline
\end{tabular}
}
\renewcommand{\arraystretch}{1.0}\vspace{-3mm}
\end{table}

The observed mass of $N(2100)\nicefrac12^+$ is compatible with three distinct interpretations. In constituent quark models with explicit SU(6) structure, such as the Isgur--Karl and Bonn models~\cite{Isgur:1978wd,Loring:2001kx}, the state may correspond either to a predominantly 20-plet configuration in the second excitation shell or to a Roper-like 56-plet excitation in the fourth shell. The latter assignment is plausible in view of the exceptionally low mass of the Roper resonance $N(1440)\nicefrac12^+$, the corresponding 56-plet state in the second shell. The two 70-plet excitations expected in the second shell are predicted at higher masses and can be identified with $N(1710)\nicefrac12^+$ and $N(1880)\nicefrac12^+$.

A complementary picture emerges from lattice QCD, where the low-lying $J^P=\nicefrac12^+$ spectrum exhibits a pronounced gap between the second and fourth excitation shells, which is populated by two hybrid baryons. After rescaling to the physical nucleon mass, these hybrids are predicted near 1.99 and 2.09\,GeV~\cite{Edwards:2012fx,Dudek:2012ag}, while we deduce 2.23\,GeV from \cite{Khan:2020ahz}. $N(2100)\nicefrac12^+$ is thus a natural hybrid candidate; the difference
in the predictions demonstrates the considerable uncertainty in the mass calculations.

For hybrid baryons, the gluonic string angular momentum cannot, in general, be absorbed by the relative motion of the two final-state hadrons, implying that one decay product carries the orbital excitation. Although this selection rule is relaxed for $N(2100)\nicefrac12^+$ because of the unequal masses of the decay products, sizeable branching fractions into $S$-wave channels such as $N(1535)\nicefrac12^-\,\pi$, $\Delta(1620)\nicefrac12^-\,\pi$, and $N(1650)\nicefrac12^-\,\pi$ are still expected for hybrid baryons and 20-plet states. Already Hey and Kelly have argued that members of the 20-plet likely would never be observed~\cite{Hey:1982aj}, since it can only be produced and decay in cascade processes. The absence of significant decay strength into the $N(1535)\nicefrac12^-\,\pi$ and $\Delta(1620)\nicefrac12^-\,\pi$ channels therefore argues against a dominant hybrid or 20-plet component in $N(2100)\nicefrac12^+$.

Statistical arguments based on $N(\pi\pi)_S$ decays suggest that $N(2100)\nicefrac12^+$ has a fully symmetric spatial wave function. The Pauli principle fixes the symmetry of the combined spin-flavor and spatial wave functions. The color wave function is antisymmetric, states belonging to the 56-, 70-, and 20-plets have symmetric, mixed-symmetry, and antisymmetric spatial wave functions, respectively. Table~\ref{tab:symmetry} lists all $N^*$ resonances included in our fit that have a symmetric spatial and a symmetric spin-flavor wave function. Except 
$N(1895)\nicefrac32^-$, all resonances have a large decay fraction to $N(\pi\pi)_S$.
The mean value is (18.2\er 2.6)\% 
to be compared to (6.6\er0.8)\% 
of $N^*\to N(\pi\pi)_S$ decays for the other 15 $N^*$ resonances. 
This suggests that 56-plet states preferentially emit the $(\pi\pi)_S$-wave transferring intrinsic orbital excitation into the relative orbital motion of the $N(\pi\pi)_S$ system. The $N(\pi\pi)_S$ branching ratio of  $N(2100)\nicefrac12^+$ is therefore consistent with the pattern observed for established 56-plet states.  
\begin{table}
    \caption{$N(\pi\pi)_S$-wave (including $Nf_0(980)$) decay branching ratios in (\%)  of $N^*$ resonances with symmetric spatial wave functions compared with that for $N(2100)\to N(\pi\pi)_S$.  }
    \label{tab:symmetry}
    \centering
    {\footnotesize
\renewcommand{\arraystretch}{1.4}
    \begin{tabular}{cccccc|c}
    \hline\hline
$N(1440)$&$N(1680)$&$N(1720)$&$N(1875)$&$N(1895)$&$N(2220)$&$N(2100)$ \\
 14\er4  & 8\er3  &20\er6  &30\er10  &2\er2  & 35\er8 &28\er6\\
 \hline\hline
    \end{tabular}
    }
\end{table}

This assignment finds further support considering the wave function. 
In constituent quark models, the spatial wave function is described in terms of oscillations within the diquark ($\rho$ oscillator) and of the diquark against the third quark ($\lambda$ oscillator). Both oscillators may be excited radially, with quantum numbers $n_\rho$ and $n_\lambda$, or orbitally, with angular momenta $l_\rho$ and $l_\lambda$. We denote the spatial wave function by $\phi_{n_\rho n_\lambda,l_\rho l_\lambda}$.

The wave function of the lowest-mass $J^P=\nicefrac12^+$ state in the fourth excitation shell is given by \cite{Loring:2002pr}
\begin{equation}
\small
\phi_{n_\rho n_\lambda, l_\rho l_\lambda} =
\frac{1}{\sqrt{6}}\phi_{20,00}
+\frac{1}{\sqrt{6}}\phi_{02,00}
+\frac{\sqrt{5}}{3}\phi_{11,00}
-\frac{1}{3}\phi_{00,22}.
\label{eq:Loring}
\end{equation}
If, as argued in Refs.~\cite{CBELSATAPS:2015kka,CBELSATAPS:2015taz,TAPS:2022ijf},  
cascade decays via intermediate resonances with internal orbital or radial excitations often proceed by components in the wave functions in which both oscillators are excited simultaneously, then the first two components in Eq.~\ref{eq:Loring} are expected to decay predominantly into non-excited final states such as $N\pi$, $\Delta(1232)\pi$, or $N\rho$. The third component may instead decay into a radially excited nucleon resonance such as $N(1440)\nicefrac12^+$ or $N(1710)\nicefrac12^+$, accompanied by a pion. The $\phi_{00,22}$ component carries orbital (L=2) excitation in both oscillators and, after a single de-excitation step, is expected to populate predominantly $N(1720)\nicefrac32^+\,\pi$ and, to a lesser extent, $N(1680)\nicefrac52^+\,\pi$, the latter being suppressed by the larger angular-momentum barrier. 

Since the relevant $J^P=\nicefrac12^+$ states around 2\,GeV, a 20-plet state in the second excitation shell, a 56-plet state in the fourth shell, and a possible hybrid baryon, are predicted at similar masses, configuration mixing is expected. The observed decay pattern may therefore reflect a superposition of different intrinsic structures rather than a single dominant configuration. Rescattering effects, for example 
$(n_\rho n_\lambda, l_\rho l_\lambda)=(02,00)\to \Delta(1232)\pi\to N(1720)\nicefrac32^+\,\pi$ or the inverse process, cannot be excluded but are expected to provide only subleading contributions.

The decay pattern of $N(2100)\nicefrac12^+$ (especially the sizeable branching ratio into $N(\pi\pi)_S$ and $N(1720)\nicefrac32^+\,\pi$, and the negligible branching ratio into $N(1535)\nicefrac12^-\,\pi$ and $\Delta(1620)\nicefrac12^-\,\pi$), deduced from new data on single- and double-polarization observables in two-neutral-pion photoproduction, provides strong support for its identification as the predominantly Roper-like excitation of the 56-plet in the fourth shell, in agreement with the prediction of the Bonn model~\cite{Loring:2001kx}.
\\[-1ex]

{\small We thank the ELSA and polarized target groups, as well as the participating institutions, for their invaluable contributions to the success of the experiment. A critical reading of the manuscript by C.~A.~Meyer is highly appreciated. This work was supported by the Deutsche Forschungsgemeinschaft (DFG, German Research Foundation) under Germany's Excellence Strategy - Cluster of Excellence ``Color meets Flavor'', EXC 3107 - Project-ID 533766364 as well as under 
CRC110 (project ID 196253076), the Schweizerischer Nationalfonds \verb|(200020_175807)| and by 
the EU Horizon 2020 research and innovation program, STRONG-2020
(Grant Agreement No. 824093).
V.~Crede acknowledges additional support from the U.S. Department of Energy, Office of Science, Office of Nuclear Physics, under Contract No. DE-FG02-92ER40735.\\[-2ex]

\bibliographystyle{apsrev} 
\bibliography{Baryon} 
\end{document}